\documentclass[cameraready]{Interspeech}

\title{Depth-Wise Reasoning Trajectory Alignment \\for Extending Large Language Models to Speech}

\author[affiliation={1}]{Weidong}{Chen}
\author[affiliation={1}]{Jiankun}{Zhao}
\author[affiliation={1}]{Yuanyuan}{Wang}
\author[affiliation={1}]{Dongrui}{Han}
\author[affiliation={1}]{Rongjie}{Huang}
\author[affiliation={1}]{\\Helen}{Meng}
\author[affiliation={1}]{Xixin}{Wu}

\address{
    $^1$ The Chinese University of Hong Kong, Hong Kong SAR, China
}

\email{\texttt{\{wdchen,jkzhao,yywang,drhan,rjhuang,hmmeng,wuxx\}@se.cuhk.edu.hk}
}

\keywords{speech language models, reasoning trajectory alignment, modality gap}

\usepackage{comment}
\usepackage{makecell}
\usepackage{multirow}

\begin{document}

\maketitle

\begin{abstract}

Leveraging large language models (LLMs) as backbones and extending them to speech is a common way to develop speech language models (SLMs), yet effectively transferring the capabilities of LLMs to SLMs remains challenging. To address this issue, we first define the layer-wise evolution of hidden representations as the depth-wise reasoning trajectory, which characterizes how models transform and understand inputs in the hidden space. We then propose to align such trajectories between LLMs and SLMs to reduce the modality gap. Specifically, we construct equivalent textual and speech inputs and obtain text-conditioned reasoning trajectories from LLMs, which are then used to supervise the learning of speech-conditioned reasoning trajectories in SLMs, encouraging SLMs to process speech in a manner analogous to how LLMs process text. Experiments on multiple benchmarks show that our method effectively extends LLMs to the speech modality while alleviating the degradation of text capabilities.

\end{abstract}

\section{Introduction}

A common approach to constructing speech language models (SLMs) is to leverage well-trained large language models (LLMs) as backbones and adapt them to speech inputs through fine-tuning \cite{salmonn,dualspeechlm,qwen2_audio,llamaomni}. In practice, this is typically achieved by introducing a speech encoder and an adapter to extract continuous speech representations and map them into the hidden space of the LLM \cite{salmonn,qwen2_audio}, or by discretizing speech signals into speech tokens that are incorporated into the LLM vocabulary \cite{spirit,xcodec,gogo}. While these approaches enable LLMs to process speech signals, how to effectively transfer the powerful text understanding and reasoning capabilities of LLMs to the speech modality remains a fundamental and challenging problem.

Most existing approaches train SLMs by aligning their final predictions via cross-entropy (CE) loss. Nevertheless, correct predictions do not guarantee correct reasoning processes. SLMs may exploit shortcuts or generate correct outputs through flawed reasoning \cite{reasoning,chain,chen2025reasoning}. More critically, such output-level supervision does not directly interact with the internal reasoning of LLMs, leaving the powerful reasoning capability of the backbone LLMs largely unexploited. Therefore, an effective extension from LLMs to SLMs should aim to align not only their final predictions but also their internal reasoning processes. 

Conventional reasoning is typically expressed as a sequence of intermediate tokens along the temporal dimension \cite{wei2022chain,thinker,deepseek}. However, such temporal reasoning traces are not readily available in standard SLM training. Instead, we consider the layer-wise evolution of hidden representations, which reflects how a model progressively interprets and refines the input across successive layers in the hidden space \cite{layer, shah2021all}, as a new form of reasoning along the depth dimension of the model. Because these hidden representations naturally exist in both LLMs and SLMs, they offer a practical and potential way to transfer the internal reasoning capabilities from LLMs to SLMs.

In this paper, we first introduce the concept of depth-wise reasoning trajectory, which is used to describe the internal reasoning in the hidden space. Subsequently, we propose a trajectory alignment loss to align the depth-wise reasoning trajectories of the frozen LLMs and the trainable SLMs during speech modality extension. Specifically, we construct different text descriptions for the speech inputs according to the type of tasks and feed the descriptions into the backbone LLMs to obtain text-conditioned depth-wise reasoning trajectories. These trajectories are then used as internal supervision to guide the learning of speech-conditioned depth-wise reasoning trajectories in SLMs. The proposed trajectory alignment loss is integrated with the conventional CE loss, jointly constraining SLMs to produce both correct final predictions and reliable internal reasoning, thereby improving performance on both speech and text tasks. The main contributions of this paper are as follows:
\begin{itemize}
\item We formulate depth-wise reasoning trajectories based on the layer-wise evolution of hidden representations and leverage the trajectories for extending LLMs to the speech modality.
\item We propose a trajectory alignment loss to align the trajectories of the backbone LLMs and SLMs, facilitating the direct transfer of internal reasoning behaviors from LLMs to SLMs.
\item Experiments on multiple benchmarks verify that the proposed method effectively extends LLMs to the speech modality while mitigating text capability degradation. Our code will be made publicly available after anonymous review.
\end{itemize}

\section{Methodology}

\begin{figure*}[ht]
  \centering
  \includegraphics[width=\linewidth]{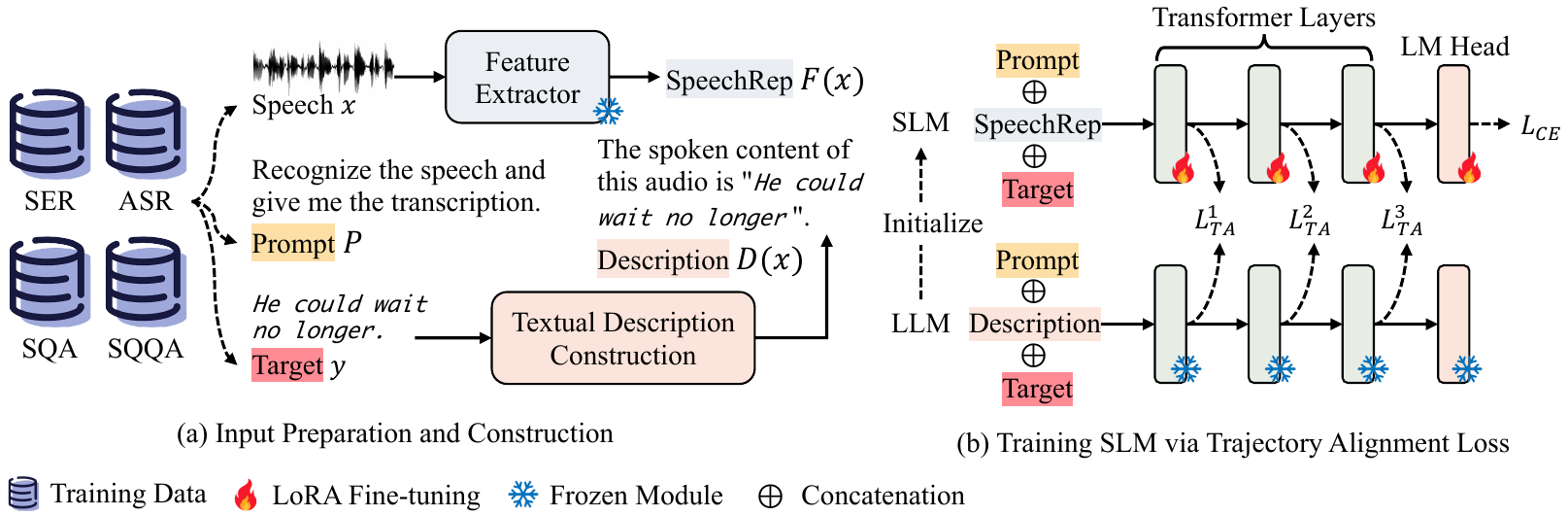}
  \caption{Framework overview. In (a), an ASR sample is used to demonstrate the data preparation and construction process. In (b), SLM is initialized from LLM and trained with the proposed trajectory alignment loss. Only three layers are plotted in LLM and SLM for simplicity. SpeechRep is the abbreviation of speech representation. LLM is frozen during the SLM training. Best viewed in color.}
  \label{fig:system}
\end{figure*}

\begin{table*}[ht]
  \caption{Templates of prompts and textual descriptions. The \texttt{metadata} within the brace is provided by the datasets. $x$ denotes the input speech and $y$ denotes the target text. In practice, we have multiple templates for each task to enhance the model robustness.}
  \label{tab:description}
  \centering
  \begin{tabular}{lll}
    \toprule
    \textbf{Task} & \textbf{Prompt $P$} & \textbf{Textual Description $D(x)$}  \\
    \midrule
    SER & Please describe the emotion of the speaker in this speech. & The emotion expressed in this audio is {\texttt{\{$y$\}}}. \\ \hline
    ASR & Recognize the speech and give me the transcription. & The spoken content of this audio is {\texttt{\{$y$\}}}. \\ \hline
    SQA & \makecell[l]{Based on the speech content, provide a text-based answer\\ to the question. The question is: \texttt{\{textual question\}}} & \texttt{\{transcript of $x$\}} \\ \hline
    SQQA & Please answer the question in the speech. & \texttt{\{transcript of $x$\}} \\
    \bottomrule
  \end{tabular}
\end{table*}

The proposed depth-wise reasoning trajectory alignment framework for extending an LLM to the speech modality, as shown in Fig.~\ref{fig:system}, comprises two main stages: input preparation for the LLM and SLM, and SLM fine-tuning with trajectory alignment loss. Specifically, for each speech input, we construct its task-dependent textual description. The well-trained LLM takes the task-specific prompt and textual description as inputs to generate the target text, while the SLM receives the corresponding task-specific prompt and speech representations. The SLM is initialized from the LLM. The LLM, serving as the provider of reference reasoning trajectories, remains frozen throughout SLM training. In the following subsections, we first formally define the depth-wise reasoning trajectory, then describe the construction of textual descriptions for different tasks, and finally present the proposed trajectory alignment loss in detail.

\subsection{Depth-wise reasoning trajectory}
\label{sec:trajectory}

In LLMs, the prediction of a target token arises through a sequence of representation transformations across successive layers. We view the hidden representations associated with the target tokens at each layer as an implicit reasoning process that culminates in the final prediction. These layer-wise representations encode progressively refined abstractions of the preceding input context. In particular, lower layers tend to capture more local and surface-level patterns, whereas higher layers increasingly emphasize semantic and task-relevant information \cite{layer,cv_analysis,bert_analysis}. Consequently, the evolution of hidden states across layers reflects how the model incrementally aggregates and filters information to form a coherent interpretation of the input. We refer to this depth-wise progression as the depth-wise reasoning trajectory, which provides a hidden-space view of the model’s internal reasoning and comprehension process.

Given a well-trained LLM $f_{\theta_{llm}}$ parameterized by $\theta_{llm}$, which typically consists of an embedding layer $E$, an $N$-layer Transformer \cite{trans} module, and a prediction head. Let $x$ denote the speech input and $y$ denote the target text output. For a given task, we construct a task-instruction-aware textual prompt $P$ and a task-dependent textual description $D(x)$ of the speech input $x$, as detailed in Section~\ref{sec:description}. Formally, the hidden representation at each layer of the LLM is defined as follows:
\begin{equation}
    h_P^i \oplus h_{D(x)}^i \oplus h_y^i = f_{\theta_{llm}}^i(E(P) \oplus E(D(x)) \oplus E(y))
  \label{equation:eq1}
\end{equation}
where $\oplus$ denotes the concatenation operation, $h^i$ represents the hidden representation produced by the $i$-th Transformer layer of the LLM, and $i \in [1, N]$. 
The subscript of $h$ indicates the component to which the hidden representation belongs. Subsequently, the $h_y^i$ corresponding to the target $y$, which characterize how the LLM implicitly interprets the input $D(x)$ and derives $y$, are collected to form the text-conditioned depth-wise reasoning trajectory $\Gamma_{llm}^{x \rightarrow y}$. Formally, the trajectory is given by:
\begin{equation}
    \Gamma_{llm}^{x \rightarrow y} = [h_y^1, h_y^2, \cdots, h_y^N]
  \label{equation:eq2}
\end{equation}

\subsection{Textual description construction}
\label{sec:description}

To encourage the SLM to emulate the manner in which its backbone LLM processes and reasons over textual inputs when handling speech signals, we establish a correspondence between speech and text by converting each speech input $x$ into an equivalent textual description $D(x)$. This textual description is then fed into the backbone LLM, allowing it to process the speech information in the text domain and to produce the corresponding text-conditioned depth-wise reasoning trajectory $\Gamma_{llm}^{x \rightarrow y}$. 

The construction of textual descriptions $D(x)$ and task prompts $P$ for different tasks is summarized in Table~\ref{tab:description}. A key principle in constructing $D(x)$ is to ensure that the backbone LLM can reliably infer the correct target output $y$ from $D(x)$. Otherwise, the resulting reasoning trajectory would be misleading and unsuitable as a supervision signal. In this work, we consider four speech understanding tasks for training the SLM: speech emotion recognition (SER), automatic speech recognition (ASR), speech question answering (SQA), and spoken-query-based question answering (SQQA). For the SER and ASR tasks, we directly expose the target label or transcription $y$ within the textual description $D(x)$. For the SQA task, the speech input $x$ consists of a spoken utterance, and each sample is accompanied by a textual question that queries the content of the speech. Accordingly, we use the transcription of the spoken utterance as the textual description $D(x)$. For the SQQA task, the speech input $x$ itself represents a spoken question, and the SLM is required to generate an answer to this spoken question. Therefore, we use the transcription of the spoken question, \textit{i.e.}, the corresponding textual question, as the $D(x)$.

Through the above task-specific construction strategies, the textual description $D(x)$ provides semantically sufficient information for the backbone LLM to infer the correct target output $y$. This enables us to extract meaningful trajectories $\Gamma_{llm}^{x \rightarrow y}$, which serve as effective supervision for training the SLM.

\subsection{Trajectory alignment loss}

\begin{figure}[t]
  \centering
  \includegraphics[width=0.8\linewidth]{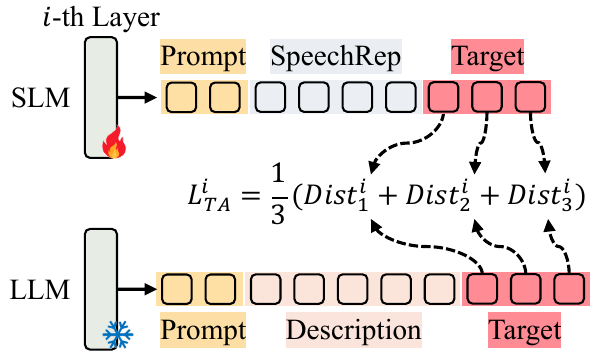}
  \caption{Calculation of the proposed trajectory alignment loss on the $i$-th layer. Target has only three tokens for simplicity.}
  \label{fig:loss}
\end{figure}

Let $f_{\theta_{slm}}$ denote an SLM initialized from the backbone LLM $f_{\theta_{llm}}$, \textit{i.e.}, $\theta_{slm} = \theta_{llm}$ at the beginning of training. Following the standard training paradigm for SLMs \cite{qwen2_audio}, we first employ a feature extractor $F$ to obtain continuous speech representations $F(x)$. Together with the task prompt $P$ and the target $y$, these inputs are fed into the SLM to produce the speech-conditioned depth-wise reasoning trajectory $\Gamma_{slm}^{x \rightarrow y}$. Formally, the calculation flow is as follows:
\begin{equation}
    \hat{h}_P^i \oplus \hat{h}_{F(x)}^i \oplus \hat{h}_y^i = f_{\theta_{slm}}^i(E(P) \oplus F(x) \oplus E(y))
  \label{equation:eq3}
\end{equation}
\begin{equation}
    \Gamma_{slm}^{x \rightarrow y} = [\hat{h}_y^1, \hat{h}_y^2, \cdots, \hat{h}_y^N]
  \label{equation:eq4}
\end{equation}
where $\hat{h}^i$ represents the hidden representation produced by the $i$-th Transformer layer of the SLM.

The proposed trajectory alignment loss $L_{TA}$, which aims to align the speech-conditioned trajectory $\Gamma_{slm}^{x \rightarrow y}$ with the text-conditioned trajectory $\Gamma_{llm}^{x \rightarrow y}$, is formulated as:
\begin{equation}
  L_{TA} = \frac{1}{N}\sum_{i=1}^{N} L_{TA}^i = \frac{1}{N}\sum_{i=1}^{N} \left(\frac{1}{m}\sum_{j=1}^{m} Dist_j^i\right)
\end{equation}
where $L_{TA}^i$ denotes the alignment loss at the $i$-th layer, $m$ is the number of tokens in the target sequence $y$, and $Dist_j^i$ computes the distance between the $j$-th token in $\hat{h}_y^i$ and the corresponding $j$-th token in $h_y^i$. Note that although $F(x)$ and $D(x)$ may differ in length, $\hat{h}_y^i$ and $h_y^i$ always have the same length because they correspond to the same target sequence $y$. This property enables fine-grained token-wise alignment between the two trajectories. The loss computation procedure is also illustrated in Figure.~\ref{fig:loss}.

\section{Experiments}

\subsection{Implementation details}

\textbf{Model details.} We employ backbone LLMs of different scales and from different model families to validate the effectiveness of the proposed method, including Llama-3.2-1B-Instruct (denoted as Llama-1B), Llama-3.2-3B-Instruct (Llama-3B) \cite{llama}, and Qwen2.5-3B-Instruct (Qwen-3B) \cite{qwen2_5}. The Whisper-large-v3 \cite{whisper} model is adopted as the feature extractor $F$ to obtain continuous speech representations from raw audio signals. The proposed SLM is initialized from a well-trained LLM and optimized using both the proposed trajectory alignment loss $L_{TA}$ and the conventional cross-entropy loss $L_{CE}$. For comparison, the baseline SLM is initialized from the same LLM but is trained using only the cross-entropy loss $L_{CE}$. All other training configurations are kept identical to ensure a fair comparison.

\noindent \textbf{Training details.} We adopt Low-Rank Adaptation (LoRA) \cite{lora} to fine-tune the SLM, with the LoRA rank set to 8, the scaling factor $\alpha$ set to 32, and the dropout rate set to 0.1. Both the feature extractor and the backbone LLM are frozen throughout training, and only the LoRA parameters are updated. The maximum context length is set to 512 tokens. We use a batch size of 8 for 3B models and 12 for 1B models. All models are trained for a maximum of 100k iterations, with the first 1k iterations serving as warm-up. AdamW \cite{adamw} optimizer with a learning rate of $2 \times 10^{-4}$ and a weight decay of 0.01 is employed. The learning rate is decayed based on a cosine annealing schedule \cite{sgdr}. All experiments are conducted using bfloat16 precision on 4 NVIDIA H100 NVL 94G GPUs.

\begin{table*}[ht]
\caption{Performance comparison between the baseline SLM trained with $L_{CE}$ and the proposed SLM trained with $L_{CE}+L_{TA}$ across different speech understanding tasks. $\varnothing$ denotes the well-trained LLM without any updates. S indicates that the speech signal is used as input, while T indicates that the transcript of the speech signal is used as input. $\Delta$T denotes the performance degradation of the SLM on text inputs compared with the backbone LLM. LQ and WQ refer respectively to the LLaMA-Questions and Web Questions datasets.}
\label{tab:result}
\centering
\tabcolsep=0.18cm
\begin{tabular}{c|c|c|ccc|ccc|ccc|ccc}
\hline
\multirow{2}{*}{Backbone} & \multirow{2}{*}{Loss} & ASR $\downarrow$ & \multicolumn{3}{c|}{SER $\uparrow$} & \multicolumn{3}{c|}{SQA $\uparrow$} & \multicolumn{3}{c|}{SQQA (LQ) $\uparrow$} & \multicolumn{3}{c}{SQQA (WQ) $\uparrow$} \\ 
& & S & S & T & $\Delta$T & S & T & $\Delta$T & S & T & $\Delta$T & S & T & $\Delta$T \\ \hline

\multirow{3}{*}{Llama-1B} & $\varnothing$ & - & - & 37.4 & - & - & \textbf{22.5} & - & - & \textbf{57.7} & - & - & \textbf{34.0} & - \\
& $L_{CE}$ & 3.85 & 67.1 & 36.9 & $-0.5$ & 30.5 & 11.5 & $-11.0$ & 14.3 & 26.0 & $-31.7$ & 20.7 & 18.2 & $-15.8$ \\
& $L_{CE} + L_{TA}$ & \textbf{3.30} & \textbf{70.3} & \textbf{45.6} & $+\textbf{8.2}$ & \textbf{33.0} & 17.3 & $-\textbf{5.2}$ & \textbf{20.7} & 40.7 & $-\textbf{17.0}$ & \textbf{26.0} & 26.3 & $-\textbf{7.7}$ \\ \hline

\multirow{3}{*}{Llama-3B} & $\varnothing$ & - & - & 46.8 & - & - & 25.5 & - & - & \textbf{68.3} & - & - & \textbf{44.7} & - \\
& $L_{CE}$ & 3.78 & 63.8 & 44.6 & $-2.2$ & 29.8 & 17.5 & $-8.0$ & 28.0 & 50.0 & $-18.3$ & 18.8 & 21.6 & $-23.1$  \\
& $L_{CE} + L_{TA}$ & \textbf{3.18} & \textbf{65.1} & \textbf{47.7} & $+\textbf{0.9}$ & \textbf{32.5} & \textbf{27.5} & $+\textbf{2.0}$ & \textbf{34.1} & 56.7 & $-\textbf{11.6}$ & \textbf{28.0} & 29.3 & $-\textbf{15.4}$  \\ \hline

\multirow{3}{*}{Qwen-3B} & $\varnothing$ & - & - & 45.9 & - & - & \textbf{30.3} & - & - & \textbf{67.7} & - & - & \textbf{41.0} & -  \\
& $L_{CE}$ & 3.86 & 52.0 & 38.9 & $-7.0$ & 30.3 & 15.8 & $-14.5$ & 39.7 & 41.7 & $-26.0$ & 20.0 & 23.7 & $-17.3$ \\
& $L_{CE} + L_{TA}$ & \textbf{3.50} & \textbf{61.5} & \textbf{46.9} & $+\textbf{1.0}$ & \textbf{33.0} & 25.5 & $-\textbf{4.8}$ & \textbf{41.2} & 50.0 & $-\textbf{17.7}$ & \textbf{21.7} & 31.9 & $-\textbf{9.1}$ \\ \hline

\end{tabular}
\end{table*}

\subsection{Datasets and evaluation metrics}

\textbf{Training data.} We train the SLM on four understanding tasks, including speech emotion recognition (SER), automatic speech recognition (ASR), speech question answering (SQA), and spoken-query-based question answering (SQQA). For ASR, we randomly select about 1.8k hours of data from the English subset of Emilia \cite{emilia}. For SER, we use Sessions 1–4 of IEMOCAP \cite{IEMOCAP}, retaining only samples labeled as Happiness, Sadness, Anger, Neutral, and Excitement. For SQA, we adopt the dataset provided by SALMONN \cite{salmonn}, in which both questions and answers are automatically generated based on LibriSpeech \cite{librispeech} transcripts using ChatGPT. For SQQA, we use the Web Questions dataset \cite{web-questions}, where spoken queries are synthesized from textual questions using a text-to-speech (TTS) engine\footnote{\url{https://huggingface.co/datasets/fixie-ai/spoken-web-questions}}. The total duration of the training data is about 2.8k hours.

\noindent \textbf{Testing data.} For ASR, we evaluate our model and the baseline models on the test-clean test set of LibriSpeech \cite{librispeech}. For SER, we use Session 5 of IEMOCAP \cite{IEMOCAP} as the test set. For SQA, we randomly select 400 data pairs from the SQA dataset provided by SALMONN \cite{salmonn} to construct a held-out test set that does not overlap with the SQA training data. For SQQA, we use the test sets of Web Questions \cite{web-questions} and LLaMA-Questions\footnote{\url{https://huggingface.co/datasets/fixie-ai/llama-questions}} \cite{llama-questions}. All models are evaluated in a zero-shot setting. All speech samples are resampled to 16k Hz. Samples longer than 20s are removed.

\noindent \textbf{Evaluation metrics.} For ASR, performance is measured using the word error rate (WER). For SER, we adopt classification accuracy (ACC) as the evaluation metric, where the model is required to correctly predict the corresponding emotion label. For both SQA and SQQA, ACC is also used to assess response correctness. The generated response for QA task is considered correct as long as it contains the ground-truth answer.

\subsection{Experimental results and analysis}

\subsubsection{Does trajectory alignment facilitate SLM learning?}

The performance of SLMs trained with different losses is summarized in Table~\ref{tab:result}. Compared with the conventional SLM trained solely with the cross-entropy loss $L_{CE}$, the SLM trained with an additional trajectory alignment loss $L_{TA}$ consistently achieves superior performance across all benchmarks. Specifically, incorporating $L_{TA}$ leads to an absolute WER reduction of 0.36\%$\sim$0.60\% on ASR task, an absolute ACC improvement of 1.3\%$\sim$9.5\% on SER task, an absolute ACC improvement of 2.5\%$\sim$2.7\% on SQA task, and an absolute ACC improvement of 1.5\%$\sim$6.4\% (1.7\%$\sim$9.2\%) on SQQA task using LLaMA-Questions dataset (Web Questions dataset). These observations indicate that, regardless of the choice of backbone LLM, the proposed reasoning trajectory alignment method effectively facilitates the extension of LLMs to the speech modality. It enables SLMs to more faithfully inherit the capabilities of LLMs, thereby improving their ability to understand speech signals and to accurately capture the semantic content, emotional cues, and underlying knowledge embedded in speech.

\subsubsection{Does trajectory alignment alleviate text degradation?}

Since SLM is initialized from pretrained LLM, SLM inherently preserves the capability to process text. To investigate how different SLM training strategies affect the original text capability, we evaluate the fine-tuned SLM using text as input and compare its performance with that of the backbone LLM. The results are presented in Table~\ref{tab:result}. Compared with the backbone LLM, the conventional training strategy leads to an absolute degradation in SER accuracy of 0.5\%$\sim$7.0\%, whereas incorporating $L_{TA}$ instead results in an absolute improvement of 0.9\%$\sim$8.2\%. For the SQA and SQQA tasks, although the text-input SLM generally underperforms the backbone LLM, incorporating the trajectory alignment loss $L_{TA}$ substantially mitigates the degradation in textual performance. In the worst case, the conventionally trained Llama-1B-based SLM suffers a performance drop of 31.7\% on the SQQA LLaMA-Questions, whereas the proposed SLM reduces this degradation to 17.0\%. Moreover, the proposed Llama-3B-based SLM even surpasses its backbone LLM on the SQA task when evaluated with textual inputs, achieving an absolute improvement of 2.0\%. These results suggest that the proposed trajectory alignment method enables the SLM to achieve improved speech understanding performance while reducing catastrophic forgetting of textual knowledge.

\subsubsection{Ablation study}

\begin{table}[t]
\caption{Ablation study on different training settings. Llama-1B is employed as the backbone LLM. LQ and WQ refer respectively to the LLaMA-Questions and Web Questions datasets.}
\label{tab:ablation}
\centering
\tabcolsep=0.18cm
\begin{tabular}{c|ccccc}
\hline
Model & ASR $\downarrow$ & SER $\uparrow$ & SQA $\uparrow$ & \makecell[c]{SQQA $\uparrow$\\(LQ)} & \makecell[c]{SQQA $\uparrow$\\(WQ)} \\ \hline
V1 & 3.40 & 68.1 & 32.3 & 19.7 & 22.0 \\ 
V2 & 3.44 & 65.1 & 30.5 & 18.3 & 22.9 \\ 
V3 & 3.42 & 66.3 & 31.3 & 18.3 & 23.2 \\ 
V4 & \textbf{3.30} & \textbf{70.3} & \textbf{33.0} & \textbf{20.7} & \textbf{26.0} \\ \hline
\end{tabular}
\end{table}

We conduct an ablation study to investigate how trajectory alignment loss $L_{TA}$ should be applied, focusing on the alignment granularity and the choice of aligned layers. Specifically, we aggregate the representations at each layer of the trajectories $\Gamma_{slm}^{x \rightarrow y}$ and $\Gamma_{llm}^{x \rightarrow y}$ into one token per layer, and conduct coarse-grained alignment accordingly (V1). We also consider two variants that align only partial trajectories: aligning the trajectories formed by the first half of the layers (V2) and aligning those formed by the second half of the layers (V3). For comparison, the full model (V4) applies the $L_{TA}$ to all layers and performs fine-grained, token-wise alignment. The experimental results are reported in Table~\ref{tab:ablation}. Comparing V1 and V4, we observe that finer-grained supervision provides richer and more informative guidance, leading to better performance. Comparing V2, V3, and V4 further indicates that applying trajectory alignment loss across all layers yields the largest performance gains.

\section{Conclusion}

In this paper, we investigate how to effectively extend LLMs to the speech modality by explicitly aligning their internal reasoning processes. We introduce the concept of depth-wise reasoning trajectories to characterize the layer-wise evolution of hidden representations associated with target tokens, and propose a trajectory alignment loss to bridge the reasoning behaviors of LLMs and SLMs during fine-tuning. By constructing task-dependent textual descriptions of speech inputs, the backbone LLM provides text-conditioned reasoning trajectories that serve as supervision for their speech-conditioned counterparts in SLMs. Experimental results on five benchmarks demonstrate the superiority of the proposed trajectory alignment method.





\bibliographystyle{IEEEtran}
\bibliography{mybib}

\end{document}